\documentclass{cup-hpl}
\usepackage{hyperref}
\usepackage{multirow}
\usepackage{graphicx}
\usepackage{amsmath}
\usepackage{xcolor}

\begin{document}


\shorttitle{Efficiency–Damage Trade-off in Hybrid Gratings}                                   
\shortauthor{Z.~Su et al.}

\title{Navigating the Diffraction Efficiency vs. Damage Resistance Trade-off in Hybrid Pulse Compression Gratings using Machine Learning}

\author[1]{Ziyao Su}
\author[2,3]{Johnny Eschbach}
\author[1,2,3,*]{Enam A. Chowdhury\corresp{chowdhury.24@osu.edu}}

\address[1]{Department of Materials Science and Engineering, The Ohio State University, Columbus, OH 43210, USA.}
\address[2]{Department of Electrical and Computer Engineering, The Ohio State University, Columbus, OH 43210, USA.}
\address[3]{Department of Physics, The Ohio State University, Columbus, OH 43210, USA.}

\begin{abstract}
Compression gratings are a critical bottleneck in high-power ultrafast laser systems, as their diffraction efficiency (DE), spectral bandwidth, and laser-induced damage threshold (LIDT) directly limit the achievable peak power. Hybrid compression gratings offer the potential to combine the broad spectral bandwidth of metallic gratings with the high damage resistance of multilayer dielectric gratings. We apply a novel optimization framework for grating geometry that directly considers both DE and laser damage resistance. By combining rigorous coupled-wave analysis (RCWA), finite-difference time-domain (FDTD) simulations incorporating electron dynamics, and Bayesian optimization, we investigate two hybrid grating architectures at 800~nm.The optimization reveals a Pareto trade-off between DE and laser damage resistance. For the Xu architecture, the optimized design achieves a 38\% improvement in LIDT, whereas for the Guan architecture, the high-efficiency bandwidth is increased by 27\% without sacrificing LIDT. These findings reveal material-dependent optimization pathways and provide physics-informed design guidelines for developing broadband, damage-resistant compression gratings for next-generation high-power ultrafast laser systems.
\end{abstract}


\maketitle

\section{\label{sec:Introduction} Introduction}
The development of chirped-pulse amplification (CPA)~\cite{Strickland1985,Danson2015} has enabled laser systems to deliver femtosecond pulses with petawatt (PW) peak powers, opening new opportunities in high-field science and laser-driven particle acceleration~\cite{Roth2001,Leemans2010}. Further advances toward next-generation ultrafast PW systems place increasingly demanding requirements on pulse-compression gratings, which must simultaneously provide broad spectral bandwidth, high diffraction efficiency (DE), and a high laser-induced damage threshold (LIDT)~\cite{Waxer2023,Wenfei2021,Bonod2016}.

Metallic gratings offer intrinsically broad bandwidth but suffer from relatively high absorption, which limits their damage resistance~\cite{Poole2013,Papadopoulos2016}. 
Multilayer dielectric (MLD) gratings provide low absorption and high diffraction efficiency~\cite{Jerald2004,Cotel2005,Guan2013,Simin2021}; however, extending their high-efficiency bandwidth requires a larger number of layers. This increases design and fabrication complexity~\cite{Steinmeyer2006,Varallyay2014,David2019}. 
Hybrid metal--dielectric gratings offer a promising alternative~\cite{Neauport2010_1,Guan2014,Xu2019}, enabling broadband operation with fewer dielectric layers and potentially higher LIDT, making them attractive for femtosecond PW-class pulse compression.

Realizing the potential of hybrid gratings requires optimization of both the surface geometry and the multilayer stack. Changes in these structures affect not only diffraction efficiency and bandwidth but also local field enhancement and energy deposition, creating a trade-off between optical performance and damage resistance. Previous studies have optimized grating structures using parameter sweeps~\cite{Liu2006,Bonod2006,Stankevicius2020,Han2023,Bashir2026}, genetic algorithms~\cite{Chen2017,Cao2018}, and simulated annealing~\cite{Wang2010,Guan2013,Guan2014}, commonly targeting broadband DE or reduced peak electric field enhancement. However, under femtosecond irradiation, explicitly accounting for the nonlinear electron dynamics governing laser-induced damage initiation~\cite{Zhang2021,Zhang2022_2,Su2026_2} provides a more accurate approach to grating geometry optimization.

In this work, we apply our recently developed optimization framework~\cite{Su2026_3} to two hybrid gratings and examine how the surface grating geometry can be tailored to maintain high DE over the target spectral bandwidth while improving resistance to ultrafast laser damage. By connecting structural design with both DE and LIDT, this study aims to guide the development of broadband hybrid gratings in next-generation PW laser systems.

\section{Methods}
\label{sec:Methods}
The grating geometry is optimized using a computational framework coupling finite-difference time-domain (FDTD) simulations, rigorous coupled-wave analysis (RCWA), and Bayesian optimization~\cite{Su2026_3}. The FDTD model includes photoionization, impact ionization, electron collisions, electron heating, and refractive index modification for dielectric–laser interactions~\cite{Su2026}. Its peak electron density provides a damage-related response metric at a specified incident fluence. The wavelength-dependent $-1^{\mathrm{st}}$-order DE was calculated using RETICOLO~\cite{Hugonin2025}, as another metric.

The scalar merit function is written as:
\begin{equation}
\label{eq:merit}
\begin{aligned}
\mathrm{MF}(\mathbf{x})={}&a[\mathrm{DE}_{\mathrm{peak}}(\mathbf{x})-\mathrm{DE}_{\mathrm{peak},0}]\\
&+b[\mathrm{DE}_{\mathrm{avg}}(\mathbf{x})-\mathrm{DE}_{\mathrm{avg},0}]\\
&-c\frac{|\lambda_{\mathrm{peak}}(\mathbf{x})-\lambda_0|}{\Delta\lambda_{\mathrm{opt}}}
-[r_n(\mathbf{x})-1],
\end{aligned}
\end{equation}
where $\mathbf{x}$ denotes the grating design parameters; $\mathrm{DE}_{\mathrm{peak}}$ and $\mathrm{DE}_{\mathrm{avg}}$ are the peak and bandwidth-averaged diffraction efficiencies, with subscript $0$ indicating reference values. The spectral penalty is defined by the deviation of $\lambda_{\mathrm{peak}}$, wavelength that achieves highest DE, from the central wavelength $\lambda_0$, normalized by the bandwidth $\Delta\lambda$, the desired bandwidth. Damage resistance is evaluated using the normalized peak electron density, $r_n=n_{e,\mathrm{peak}}/n_{e,\mathrm{crit}}$, where $n_{e,\mathrm{crit}}$ is the critical plasma density. When $r_n \geq 1$, we consider the onset of damage happens. The coefficients $a$, $b$, and $c$ weight the respective contributions to the merit function.

The optimization uses Ax and BoTorch~\cite{Olson2025,Balandat2020}, with a Gaussian-process surrogate and an upper confidence bound acquisition function. FDTD and RCWA simulations provide the damage-related and optical performance metrics for each candidate design. Bayesian optimization is guided by a scalar merit function balancing diffraction efficiency and damage resistance. The Pareto frontiers are subsequently identified from the nondominated solutions among the evaluated designs.

\section{Setup}
\begin{figure}[htbp]
\centering
\includegraphics[width=\linewidth]{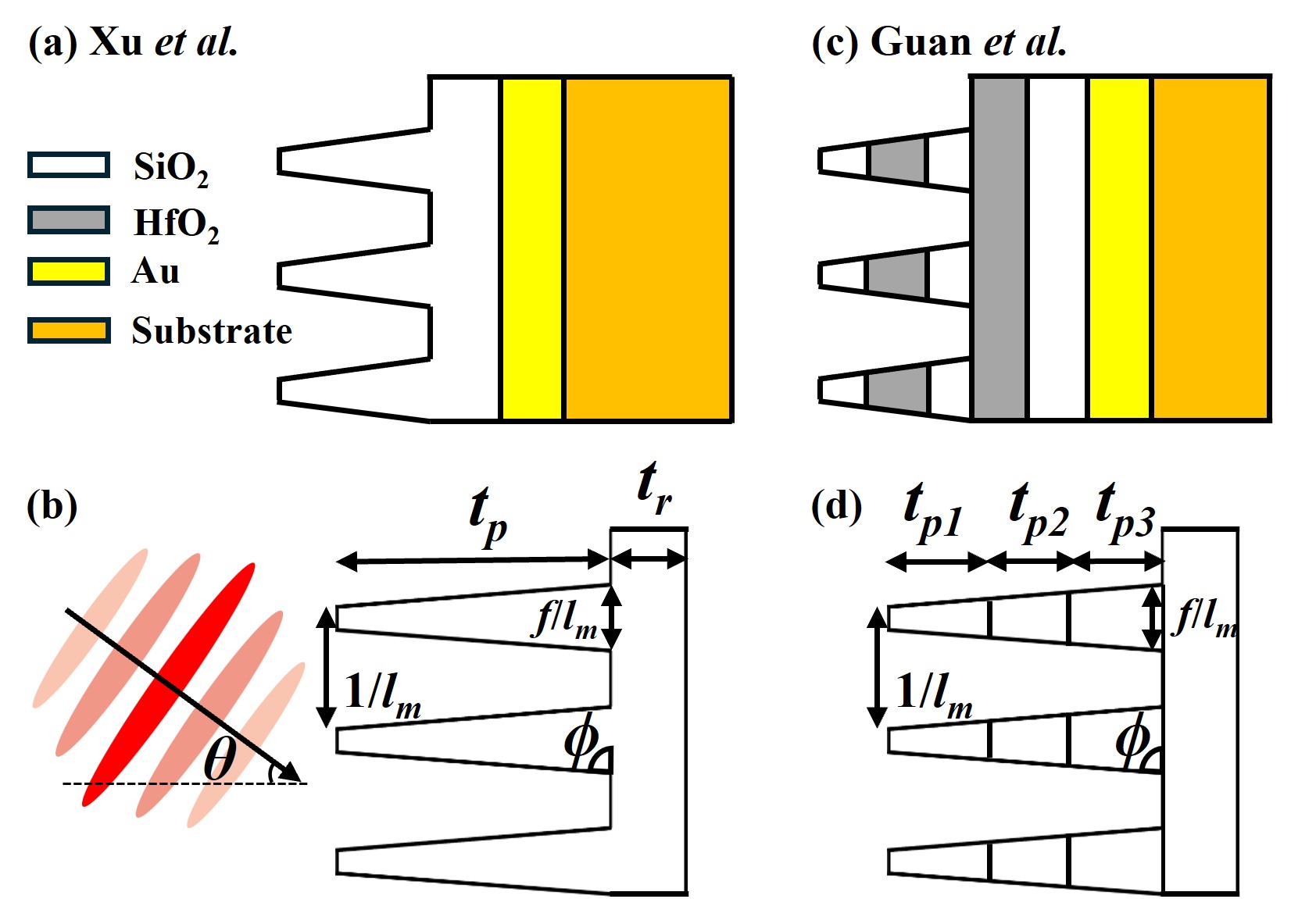}
\caption{Hybrid grating architectures and geometric optimization parameters. (a) Xu prototype design is under 800~nm, 30~fs, $s$-polarized irradiation at an incidence angle of $65^\circ$. (b) Xu design optimization parameters include: pillar thickness $t_p$, residual thickness $t_r$, period $1/l_{\mathrm{m}}$, base duty cycle $f$, sidewall angle $\phi$, and incidence angle $\theta$. (c) Guan prototype  design is under 800~nm, 45~fs, $s$-polarized irradiation at an incidence angle of $53^\circ$. (d) Additional optimization parameters for Guan design are: $t_{p1}$, $t_{p2}$, and $t_{p3}$. 
White, gray, yellow, and orange denote SiO$_2$, HfO$_2$, Au, and the substrate, respectively. Schematics are not to scale.}
\label{fig:prototype_setup}
\end{figure}

Two hybrid grating designs, proposed by Xu \textit{et al.}~\cite{Xu2019} and Guan \textit{et al.}~\cite{Guan2014}, were selected as prototypes for geometry optimization. Both designs incorporate a gold layer beneath the dielectric grating structure but differ in their dielectric layer configurations. The Guan design contains alternating SiO$_2$ and HfO$_2$ regions, including a sandwich structure in pillars, whereas the Xu design has only a SiO$_2$ layer above Au, as shown in Fig.~\ref{fig:prototype_setup} (a) and (c).

\subsection{Optimization Setup}

The optimization preserves the main stacks while varying the geometric configurations on the surface. The optimization parameters include the duty cycle $f$, line density $l_{\mathrm{m}}$, angle of incidence $\theta$, and pillar sidewall angle $\phi$. 

For the Xu design, a single pillar thickness $t_p$ and a residual layer thickness $t_r$, are considered, giving
\begin{equation}
\mathbf{x}_{\mathrm{Xu}}
=
[f,l_{\mathrm{m}},t_p,t_r,\theta,\phi].
\end{equation}

For the Guan design, the three layers within the pillar are represented by independently adjustable thicknesses, $t_{p1}$, $t_{p2}$, and $t_{p3}$. The corresponding optimization space is defined as
\begin{equation}
\mathbf{x}_{\mathrm{Guan}}
=
[f,l_{\mathrm{m}},t_{p1},t_{p2},t_{p3},\theta,\phi].
\end{equation}

The parameter bounds are shown in Table \ref{tab:input_bounds} below. The more details of the prototype designs are reported in original works~\cite{Xu2019,Guan2014}. 

\begin{table}[htbp]
\centering
\caption{Input parameter bounds for the Xu and Guan grating designs.}
\label{tab:input_bounds}
\begin{tabular}{lcc}
\hline
\textbf{Parameter} & \textbf{Xu} & \textbf{Guan} \\
\hline
$\theta$ ($^\circ$)       & [60, 70]        & [50, 56]     \\
$t_{p1}$ (nm)             & --              & [50, 200]    \\
$t_{p2}$ (nm)             & --              & [50, 200]    \\
$t_{p3}$ (nm)             & --              & [50, 200]    \\
$t_p$ (nm)                & [400, 1100]     & --           \\
$t_r$ (nm)                & [300, 900]      & --           \\
$l_m$ (mm$^{-1}$)         & [1400, 1700]    & [1600, 1800] \\
$f$                       & [0.45, 0.65]    & [0.35, 0.55] \\
$\phi$ ($^\circ$)         & [80, 90]        & [70, 90]     \\
\hline
\end{tabular}
\end{table}

The weighting coefficients in Eq.~\eqref{eq:merit} are set to $a=5$, $b=10$, and $c=0.6$.
The peak electron density is normalized to the critical plasma density at the central wavelength of $\lambda_0=800$~nm, $n_{e,\mathrm{crit}}\approx 1.74\times10^{21}~\mathrm{cm^{-3}}$.
The average efficiency is evaluated over the 700--900~nm optimization interval, with a width of $\Delta\lambda_{\mathrm{opt}}=200$~nm.
More details of the Bayesian optimization configuration can be found in Ref.~\cite{Su2026_3}.

\subsection{Numerical Simulation Setup}

The FDTD simulations are performed with spatial resolutions of 12 and 10~nm and temporal resolutions of 0.0283 and 0.0236~fs for the Xu and Guan designs, respectively. Both designs are under $s$-polarized laser irradiation at a central wavelength of 800~nm. Following the original works, pulse durations of 30~fs and 45~fs are used for the Xu and Guan designs, respectively, and total simulation time is 130~fs.
A 4$^\mathrm{th}$-order super-Gaussian spatial beam profile is employed to reduce the sensitivity of the calculated peak electron density to the lateral position of the incident beam relative to the grating structure. This enables a more consistent comparison of laser-induced damage resistance among different candidate geometries.
During optimization, all Xu candidates and the corresponding prototype comparison are evaluated at $0.60~\mathrm{J/cm^2}$, whereas all Guan candidates and the corresponding prototype comparison are evaluated at $0.25~\mathrm{J/cm^2}$. 
For the RCWA calculations, 43 retained spatial harmonics (orders -21 to +21) are used in the modal expansion, and show good convergence.

The material parameters used in the FDTD and RCWA simulations are summarized in Table~\ref{tab:mat_prop}.

\begin{table*}[htbp]
\centering
\caption{Material properties used in the simulations of the Xu and Guan hybrid grating designs. $W_0$ is the band gap, $\tilde{n}$ is the complex refractive index, $m_e^*$ and $m_h^*$ are the electron and hole effective masses, respectively, and $\rho$ is the mass density.}
\label{tab:mat_prop}
\begin{tabular}{llccccc}
\hline
Design & Material & $W_0$ (eV) &
$\tilde{n}$ &
$m_e^*$ (a.u.) &
$m_h^*$ (a.u.) &
$\rho$ (g/cm$^3$) \\
\hline
Xu   & SiO$_2$ & 8.5 & 1.44 & 0.50 & 8.00 & 2.20 \\
     & Au      & --- & $0.18+i5.00$ & 1.00 & 1.00 & 19.32 \\
\hline
Guan & SiO$_2$ & 9.0 & 1.44 & 0.60 & 8.00 & 2.20 \\
     & HfO$_2$ & 5.7 & 1.96 & 1.09 & 1.12 & 9.68 \\
     & Au      & --- & $0.18+i5.00$ & 1.00 & 1.00 & 19.32 \\
\hline
\end{tabular}
\end{table*}

\section{Results}
\label{sec:results}
\subsection{Prototype}

\begin{figure*}[htbp]
\centering
\includegraphics[width=\linewidth]{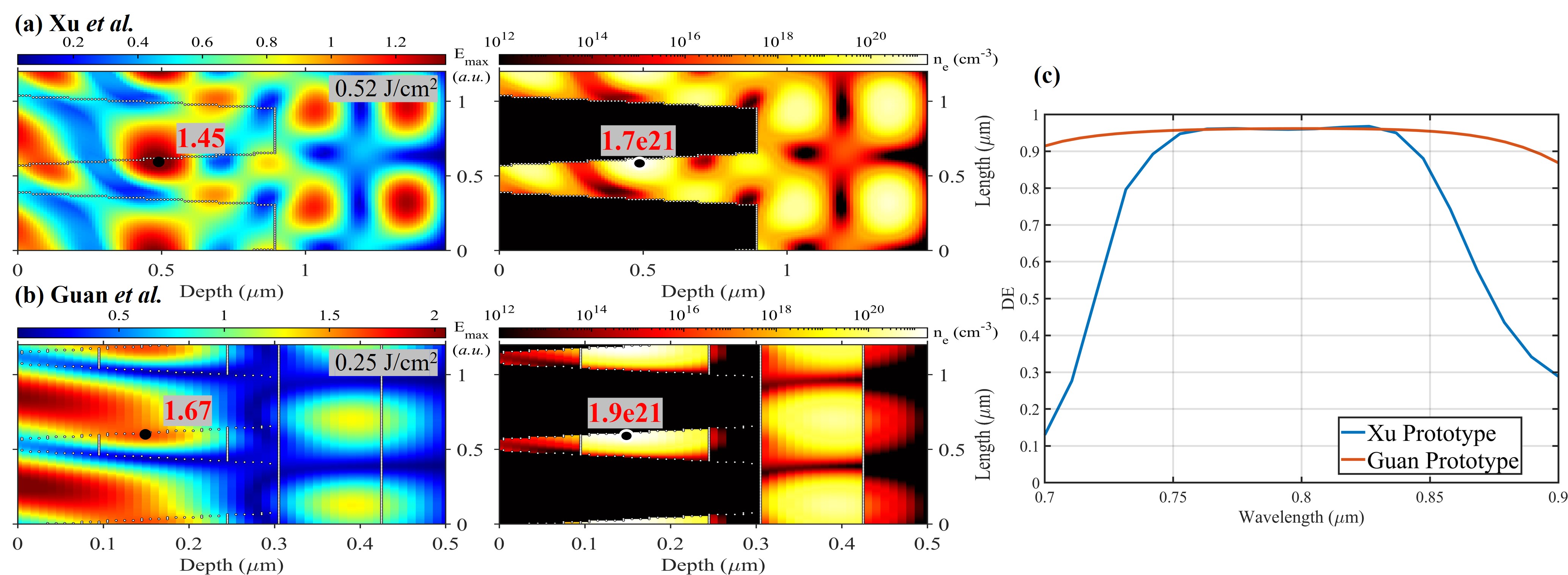}
\caption{Prototype gratings damage responses and DE performances. (a) Xu prototype electric-field amplitude (left) and electron density distribution (right) at determined LIDT of $0.52~\mathrm{J/cm^2}$. (b) Corresponding Guan prototype distributions at its LIDT of $0.25~\mathrm{J/cm^2}$. Black dots identify likely damage initiation spots. (c) Calculated $-1^\mathrm{st}$-order DE spectra of both prototypes.}
\label{fig:prototypes}
\end{figure*}

The field and electron density distributions of the prototype designs are shown in Fig.~\ref{fig:prototypes} at their respective single shot LIDTs of $0.52~\mathrm{J/cm^2}$ for Xu and $0.25~\mathrm{J/cm^2}$ for Guan, when both prototypes exhibit peak electron densities of approximately $1.7\times10^{21}~\mathrm{cm^{-3}}$, close to the critical plasma density at 800 nm at the center of the pillar sidewall. 
These calculated thresholds are slightly lower than the previously reported values of $0.60~\mathrm{J/cm^2}$ for Xu, obtained from simulations, and $0.32~\mathrm{J/cm^2}$ for Guan, obtained experimentally. The discrepancies may arise from differences in the damage onset criteria and laser beam profiles, including the use of a super-Gaussian spatial profile in the present simulations. Nevertheless, the calculated thresholds are in reasonable agreement with the original studies.
The Xu prototype exhibits a relatively narrow high-efficiency bandwidth of 103.7~nm above 90\% DE, whereas the Guan prototype maintains high DE over a broader bandwidth of 193.2~nm.
Since laser-induced damage initiates in the near-surface dielectric layers of both designs, the damage analysis in this work focuses exclusively on the dielectric regions. A more detailed investigation of laser-induced damage mechanisms and the role of the metallic layer is presented elsewhere~\cite{Su2026_2}.

\subsection{Xu Design Optimization}
\label{sec:Xu}
\begin{figure*}[htbp]
\centering
\includegraphics[width=\linewidth]{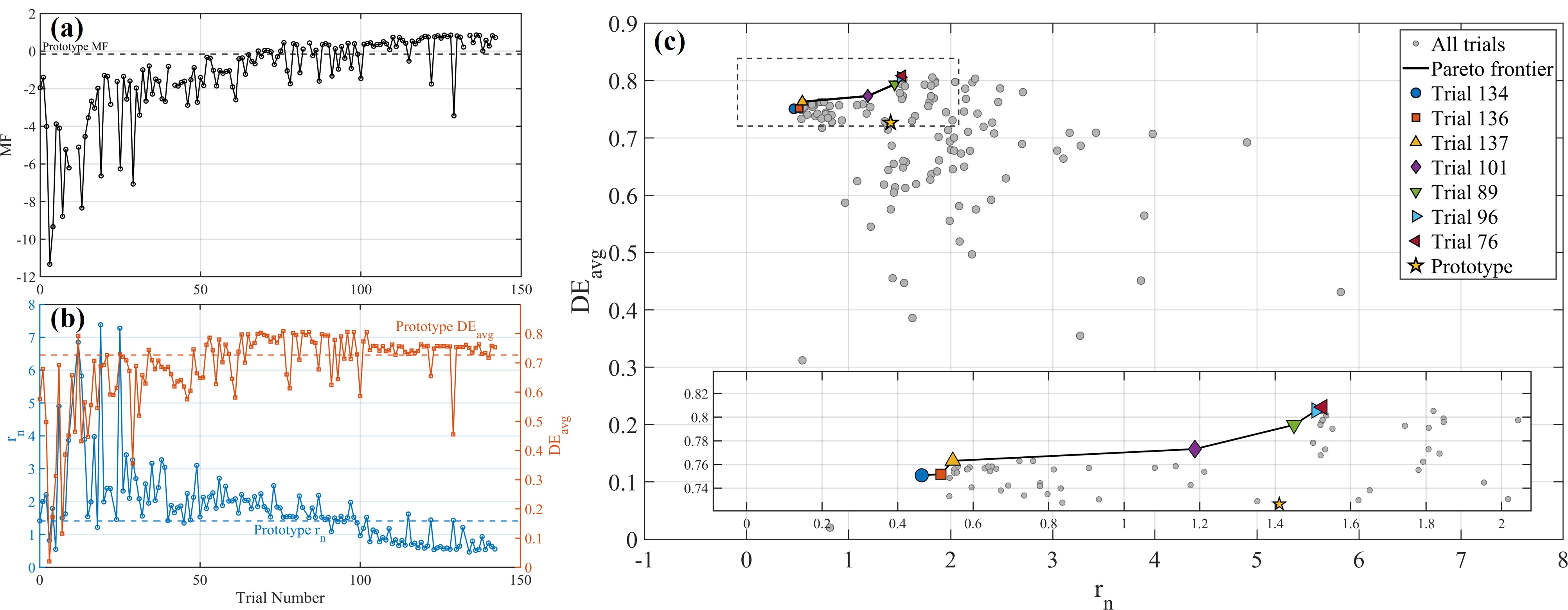}
\caption{Xu design optimization overview at $0.60~\mathrm{J/cm^2}$. (a) Merit function for each evaluated trial. (b) Normalized peak electron density $r_n$ (blue) and average DE over 700--900~nm (orange). Dashed lines show the prototype references, approximately $\mathrm{MF}\approx-0.16$, $r_n\approx1.4$, and $\mathrm{DE}_{\mathrm{avg}}\approx0.73$. The first ten trials are randomly selected. (c) Pareto of optimized Xu designs showing trade-off between DE and electron excitation. Gray circles represent all evaluated candidates, the star represents the prototype, and colored markers indicate trials 134, 136, 137, 101, 89, 96, and 76 along the nondominated Pareto frontier. Higher $\mathrm{DE}_{\mathrm{avg}}$ and lower $r_n$ are preferred. The inset enlarges the region indicated by the dashed rectangle.}
\label{fig:MF_Pareto_Xu}
\end{figure*}

The Xu design optimization history in Fig.~\ref{fig:MF_Pareto_Xu}(a-b) shows substantial improvement over approximately 140 trials. Candidates exceeding the prototype MF begin to appear around trials 65--70, with average DE reaching 0.80--0.81, although electron densities remain near or above the prototype value. After approximately 100 trials, the search shifts toward lower electron densities, with some candidates reaching nearly half the prototype value while maintaining average DE around 0.74--0.76, slightly above the prototype average of 0.73. The relatively low prototype average DE results from evaluating it over a 200~nm bandwidth, whereas its bandwidth (DE above 90\%) spans only 103.7~nm. Despite the modest decrease in DE from its intermediate peak, the MF continues to improve, primarily driven by reduced electron excitation.

Figure~\ref{fig:MF_Pareto_Xu}(c) illustrates the trade-off between electron density and average DE among the optimized designs. Along the Pareto frontier, trial 134 achieves the lowest electron density ($r_n\approx0.46$) with an average DE of 0.75, while trial 76 reaches the highest average DE of 0.81 at $r_n\approx1.5$. Trial 101 provides an intermediate solution at $(r_n,\mathrm{DE}_{\mathrm{avg}})\approx(1.2,0.77)$. Compared with the prototype $(1.4,0.73)$, trials 134 and 101 improve both objectives, whereas trial 76 favors DE at the expense of damage resistance.

\begin{figure*}[htbp]
\centering
\includegraphics[width=\textwidth]{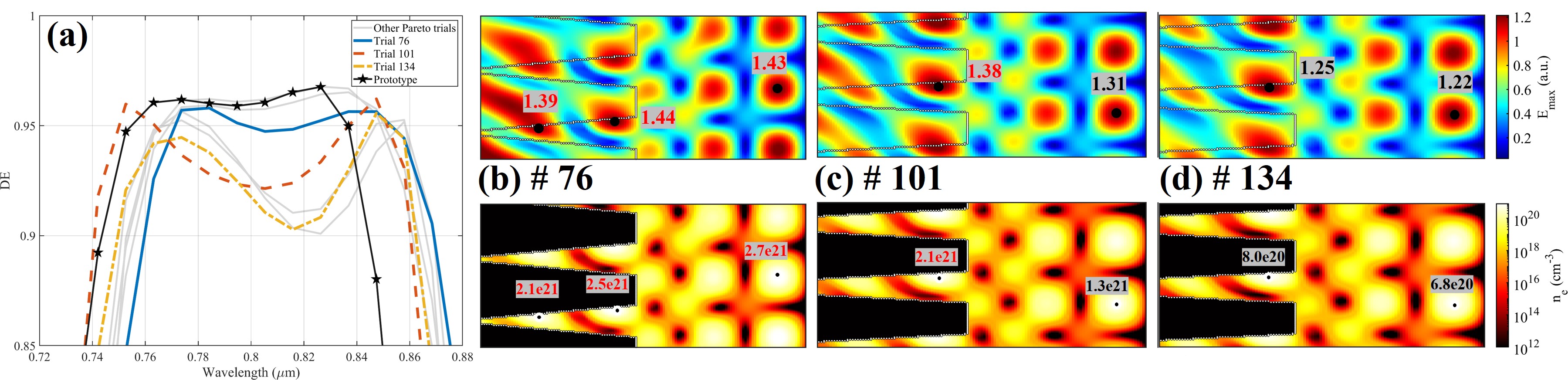}
\caption{DE, electric field, and electron density of selected Xu designs. (a) DE spectra for trials 76, 101, and 134, the prototype (black stars), and other plotted Pareto candidates (gray curves). (b)--(d) Electric field amplitude (top) and electron density (bottom) distributions for trials 76, 101, and 134, respectively, at $0.60~\mathrm{J/cm^2}$.}
\label{fig:Selected_Xu}
\end{figure*}

On the other hand as shown in Fig.~\ref{fig:Selected_Xu}(a), trial 76 maintains higher central DE near 95--96\%, while trials 101 and 134 exhibit lower central efficiencies but improved performance toward the spectral edges. 
The electron density distributions reveal three likely damaged spots: two along the pillar and one near the gold layer. In trial 76, all three sites reach the critical plasma density, whereas in trial 101, only the lower pillar sidewall reaches this threshold. In contrast, none of these sites reaches the critical density in trial 134, indicating substantially suppressed electron excitation throughout the structure, as shown in Fig.~\ref{fig:Selected_Xu}(b-d) 
The calculated LIDTs for trials 134, 101, and 76 are $0.72~\mathrm{J/cm^2}$, $0.57~\mathrm{J/cm^2}$, and $0.48~\mathrm{J/cm^2}$, respectively. Trial 134 reduces the peak electron density to $8.0\times10^{20}~\mathrm{cm^{-3}}$, approximately 70\% below trial 76, despite only a 13\% reduction in the maximum electric field amplitude (1.44 to 1.25). This difference highlights the nonlinear sensitivity of electron excitation to local field enhancement and the importance of considering electron dynamics rather than field amplitude alone when evaluating damage resistance.

\subsection{Guan Design Optimization}
\label{sec:Guan}
\begin{figure*}[htbp]
\centering
\includegraphics[width=\linewidth]{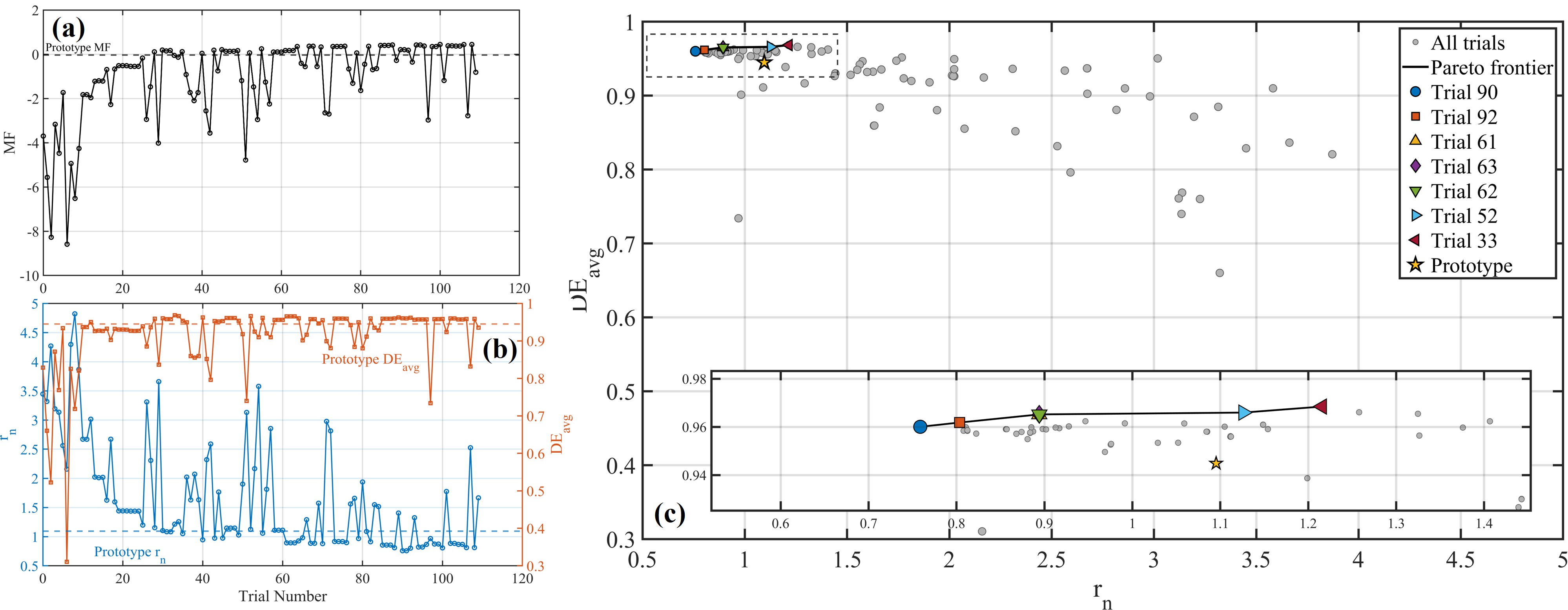}
\caption{Guan design optimization overview. (a) Merit function for each evaluated trial. (b) Normalized peak electron density $r_n$ (blue) and average DE over 700--900~nm (orange). Dashed lines show the prototype references, $\mathrm{MF}\approx0$, $r_n\approx1.1$, and $\mathrm{DE}_{\mathrm{avg}}\approx0.94$. The first ten trials are randomly selected. (c) Pareto of optimized Guan designs showing trade-off between DE and electron excitation. Gray circles represent all evaluated candidates, the star represents the prototype, and colored markers indicate trials 90, 92, 61, 63, 62, 52, and 33 along the nondominated Pareto frontier. Higher $\mathrm{DE}_{\mathrm{avg}}$ and lower $r_n$ are preferred. The inset enlarges the region indicated by the dashed rectangle.}
\label{fig:MF_Pareto_Guan}
\end{figure*}

The Guan prototype already exhibits high average DE over the target spectral range, leaving limited room for further optical improvement. As shown in Fig.~\ref{fig:MF_Pareto_Guan} (a-b), candidates begin to exceed the prototype MF around trial 30. Subsequent high-performing designs achieve MF values of approximately 0.2--0.4, with average DE remaining near 0.96--0.97 and $r_n$ decreasing to approximately 0.75--0.95, compared with 1.1 for the prototype. Overall, the optimization achieves modest improvements in both DE and electron density, with the MF improvement driven primarily by reduced electron excitation.

Along the Pareto frontier shown in Fig.~\ref{fig:MF_Pareto_Guan}(c), trial 90 achieves the lowest electron density ($r_n\approx0.76$) with an average DE of 0.96, while trial 33 reaches the highest average DE of 0.97 at $r_n\approx1.2$. Trial 63 provides an intermediate solution at $(r_n,\mathrm{DE}_{\mathrm{avg}})\approx(0.90,0.97)$. Compared with the prototype $(1.1,0.94)$, trials 90 and 63 improve both objectives, whereas trial 33 favors DE at the expense of damage resistance. The small variation in DE across the frontier highlights that substantial reductions in electron density can be achieved with minimal loss in optical efficiency.
However, the calculated LIDTs of the three selected designs vary only slightly, ranging from $0.24$ to $0.27~\mathrm{J/cm^2}$. This limited variation may be attributed to damage initiation within the HfO$_2$ pillar, where the relatively small bandgap facilitates electron excitation even at lower field intensities, making the LIDT less sensitive to variations in local field amplitude.

\begin{figure*}[htbp]
\centering
\includegraphics[width=\textwidth]{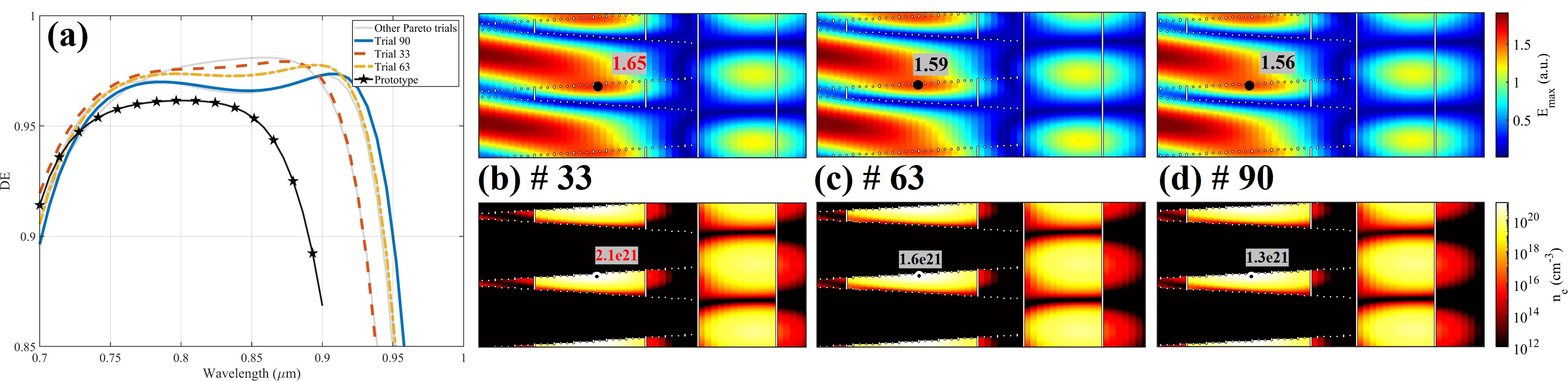}
\caption{DE, electric field, and electron density of selected Guan designs.  (a) DE spectra for trials 33, 63, and 90,  the prototype (black stars), and other plotted Pareto candidates (gray curves). (b)--(d)  Electric field amplitude (top) and electron density (bottom) distributions for trials 33, 63, and 90, respectively, at $0.25~\mathrm{J/cm^2}$.}
\label{fig:Selected_Guan}
\end{figure*}

Fig.~\ref{fig:Selected_Guan}(a) shows that the optimized designs extend the high-efficiency bandwidth toward longer wavelengths, maintaining DE above 90\% up to approximately 930--950~nm, compared with 900~nm for the prototype. Despite slight differences in peak electron density, the spatial distributions remain similar, with hot-spots concentrated at the center pillar sidewalls of HfO$_2$ layer. The corresponding field amplitudes also vary modestly, as shown in Fig.~\ref{fig:Selected_Guan}(b-d).

Table~\ref{tab:optimized_gratings} summarizes the performance improvements of the selected optimized designs compared with their respective prototypes.

\begin{table*}[htbp]
\centering
\caption{Comparison of the prototype and selected optimized grating designs for Guan and Xu. The calculations use a super-Gaussian incident beam profile. The bandwidth $\Delta\lambda$ represents the spectral range over which the diffraction efficiency exceeds 90\%. Percentage changes are relative to the corresponding prototype designs.}
\label{tab:optimized_gratings}
\renewcommand{\arraystretch}{1.35}
\setlength{\tabcolsep}{9pt}
\begin{tabular}{llccc}
\hline
Design & Trial &
LIDT (J/cm$^2$) &
$\Delta\lambda$ (nm), DE $>90\%$ &
DE at $\lambda_0$\\
\hline

\multirow{4}{*}{Guan}
& Prototype
& 0.25
& 193
& 96.15\%\\

& \#33
& 0.24 ($\approx$)
& 232 ($\uparrow 20\%$)
& 97.58\%\\

& \#63
& 0.25 ($\approx$)
& 246 ($\uparrow 27\%$)
& 97.36\%\\

& \#90
& 0.27 ($\approx$)
& 245 ($\uparrow 27\%$)
& 96.92\%\\

\hline

\multirow{4}{*}{Xu}
& Prototype
& 0.52
& 104
& 95.98\%\\

& \#76
& 0.48 ($\downarrow 8\%$)
& 108 ($\approx$)
& 94.93\%\\

& \#101
& 0.57 ($\uparrow 10\%$)
& 118 ($\uparrow 13\%$)
& 92.24\%\\

& \#134
& 0.72 ($\uparrow 38\%$)
& 116 ($\uparrow 12\%$)
& 91.76\%\\

\hline
\end{tabular}
\end{table*}

\section{Discussion}
\label{sec:discussion}

The two Pareto frontiers suggest distinct optimization strategies. The Xu design exhibits a substantial trade-off between average DE and ionization suppression, accompanied by variations in spectral shape. In contrast, the Guan design maintains high average DE over a comparatively broad range of peak electron densities while extending the high-efficiency spectral coverage toward longer wavelengths. These differences suggest that the preferred optimization strategy may depend on the damage-limiting material. For SiO$_2$-limited designs, optimization may prioritize improving the LIDT at the expense of a moderate reduction in DE. For HfO$_2$-limited designs, given the smaller bandgap of HfO$_2$ and the potentially stronger sensitivity of ionization to local electric field variations near the damage threshold, greater emphasis may be placed on extending the high-efficiency bandwidth while tolerating a increase in peak electron density, provided that the associated reduction in LIDT remains small and acceptable.

From a geometric design perspective, the duty cycle $f$ emerges as an important parameter for improving damage resistance. As shown in Table~\ref{tab:Xu_parameters}, where the selected trials are arranged in ascending order of peak electron density, designs exhibiting lower electron densities tend to concentrate around $f = 0.5$, near the lower end of the search range of $0.45 \leq f \leq 0.65$. A similar trend is observed for the Guan design as shown in Table~\ref{tab:Guan_parameters}, where designs with favorable damage resistance exhibit duty cycles around $f = 0.45$. These consistent observations across the two architectures suggest that smaller duty cycles, particularly within the range of $0.4 \leq f \leq 0.5$ rather than $0.5 \leq f \leq 0.6$, may provide a promising starting point for designing high-LIDT gratings. Nevertheless, the optimal duty cycle remains dependent on the overall grating architecture and its interplay with other geometric parameters.

\begin{table*}[htbp]
\centering
\caption{Geometric parameters of the Xu prototype and selected Pareto-frontier designs.}
\label{tab:Xu_parameters}
\begin{tabular}{lcccccc}
\hline
Trial & $f$ & $t_p$ (nm) & $t_r$ (nm) &
$l_m$ (mm$^{-1}$) & $\theta$ ($^\circ$) & $\phi$ ($^\circ$) \\
\hline
Prototype & -- & -- & -- & -- & -- & -- \\
134 & 0.4997 & 611 & 857 & 1588 & 66.99 & 83.98 \\
136 & 0.5008 & 615 & 865 & 1570 & 67.39 & 83.18 \\
137 & 0.4898 & 621 & 862 & 1578 & 67.02 & 83.18 \\
101 & 0.4856 & 698 & 823 & 1618 & 65.31 & 83.76 \\
89  & 0.4977 & 783 & 849 & 1604 & 65.97 & 80.00 \\
96  & 0.5016 & 785 & 849 & 1596 & 65.51 & 80.00 \\
76  & 0.5227 & 784 & 850 & 1596 & 65.16 & 80.00 \\
\hline
\end{tabular}
\end{table*}

\begin{table*}[htbp]
\centering
\caption{Geometric parameters of the Guan prototype and selected Pareto-frontier designs.}
\label{tab:Guan_parameters}
\begin{tabular}{lccccccc}
\hline
Trial & $f$ & $t_{p1}$ (nm) & $t_{p2}$ (nm) &
$t_{p3}$ (nm) & $l_m$ (mm$^{-1}$) &
$\theta$ ($^\circ$) & $\phi$ ($^\circ$) \\
\hline
Prototype & -- & -- & -- & -- & -- & -- & -- \\
90 & 0.4427 & 50 & 188 & 72 & 1788 & 56.00 & 74.03 \\
92 & 0.4503 & 50 & 179 & 70 & 1800 & 56.00 & 74.10 \\
62 & 0.4551 & 50 & 200 & 70 & 1800 & 54.49 & 72.31 \\
52 & 0.4692 & 50 & 176 & 105 & 1800 & 53.15 & 70.00 \\
33 & 0.4758 & 91 & 168 & 77 & 1797 & 53.25 & 70.97 \\
\hline
\end{tabular}
\end{table*}

One numerical limitation arises from the finite spatial resolution of the FDTD simulations. With spatial grid sizes of 12~nm and 10~nm for the Xu and Guan designs, respectively, the effective geometries implemented in the FDTD simulations may deviate slightly from the nominal parameters reported in the corresponding tables. However, sensitivity tests conducted in our previous work~\cite{Su2026_3} demonstrated that individual geometric perturbations within two spatial grid cells, including variations in layer thickness and duty cycle, resulted in less than 3\% variation in the peak electron density. Owing to the strong nonlinear dependence of electron density on incident fluence near the damage threshold, the corresponding variation in the estimated LIDT is expected to be even smaller. These results suggest that the numerical uncertainty introduced by geometric discretization is unlikely to substantially affect the overall optimization trends or the conclusions drawn from the Pareto frontiers.

\section{Conclusion}
\label{sec:Conclusion}

This work applies a multi-objective Bayesian optimization framework that integrates RCWA with carrier-dynamics FDTD simulations to simultaneously optimize the diffraction performance and damage resistance of hybrid gratings. The framework extends conventional grating design beyond diffraction efficiency and electric field suppression, enabling a more physically informed approach to the development of high-performance gratings for ultrashort, high-intensity laser systems.

The Pareto frontiers reveal the inherent trade-off between diffraction efficiency and damage resistance, while demonstrating that simultaneous improvements in both metrics relative to the reference designs can be achieved through appropriate geometric optimization. 
More importantly, the differences between the two investigated architectures highlight the importance of material-dependent ionization dynamics in determining optimization strategies.

Beyond the two hybrid grating designs investigated here, the proposed methodology provides a generalizable computational framework for the inverse design of optical components for high-power laser systems. Its ability to incorporate nonlinear material responses into multi-objective optimization offers opportunities to explore complex design spaces that are otherwise difficult to navigate through conventional parametric studies. 
Future extensions could incorporate fabrication tolerances, and more comprehensive damage models as additional objectives or constraints, facilitating the development of optical components for next-generation high-power ultrafast laser systems.

\section*{Acknowledgements}
\noindent This work was supported by the US Department of Energy Office of Accelerator R\&D and Production (ARDAP) (DE-SC0025577), and United States Air Force Office of Scientific Research (FA9550-25-1-0297). The authors also acknowledge the support of the Ohio Supercomputer Center (OSC) where part of the work was carried out.

\bibliographystyle{unsrtnat}
\bibliography{manuscript.bib}

@article{Strickland1985,
title = {Compression of amplified chirped optical pulses},
journal = {Optics Communications},
volume = {55},
number = {6},
pages = {447-449},
year = {1985},
issn = {0030-4018},
doi = {https://doi.org/10.1016/0030-4018(85)90151-8},
url ={https://www.sciencedirect.com/science/article/pii/0030401885901518},
author = {Donna Strickland and Gerard Mourou}
}

@article{Danson2015, 
title = {Petawatt class lasers worldwide}, 
volume = {3}, 
DOI = {10.1017/hpl.2014.52}, 
journal = {High Power Laser Science and Engineering}, 
author = {Danson, Colin and Hillier, David and Hopps, Nicholas and Neely, David}, 
year = {2015},
pages = {e3}
}

@article{Leemans2010,
author = {Leemans, W. P. and Duarte, R. and Esarey, E. and Fournier, S. and Geddes, C. G. R. and Lockhart, D. and Schroeder, C. B. and Toth, C. and Vay, J.‐L. and Zimmermann, S.},
title = {The Berkeley Lab Laser Accelerator (BELLA): A 10 GeV Laser Plasma Accelerator},
journal = {AIP Conference Proceedings},
volume = {1299},
number = {1},
pages = {3-11},
year = {2010},
month = {Nov},
issn = {0094-243X},
doi = {10.1063/1.3520352},
url = {https://doi.org/10.1063/1.3520352},
}

@article{Roth2001,
title = {Fast Ignition by Intense Laser-Accelerated Proton Beams},
author = {Roth, M. and Cowan, T. E. and Key, M. H. and Hatchett, S. P. and Brown, C. and Fountain, W. and Johnson, J. and Pennington, D. M. and Snavely, R. A. and Wilks, S. C. and Yasuike, K. and Ruhl, H. and Pegoraro, F. and Bulanov, S. V. and Campbell, E. M. and Perry, M. D. and Powell, H.},
journal = {Phys. Rev. Lett.},
volume = {86},
issue = {3},
pages = {436--439},
numpages = {0},
year = {2001},
month = {Jan},
publisher = {American Physical Society},
doi = {10.1103/PhysRevLett.86.436},
url = {https://link.aps.org/doi/10.1103/PhysRevLett.86.436}
}

@book{Waxer2023,
title={Petawatt Laser Systems},
author={Waxer, Leon and Kruschwitz, Brian and Bromage, Jake},
year={2023},
publisher={SPIE Press},
doi={10.1117/3.2674218}
}

@article{Wenfei2021,
author = {Wenfei Zhang and Weijin Kong and Guomei Wang and Fei Xing and Fang Zhang and Huanian Zhang and Shenggui Fu},
title = {{Review of pulse compression gratings for chirped pulse amplification system}},
volume = {60},
journal = {Optical Engineering},
number = {2},
publisher = {SPIE},
pages = {020902},
year = {2021},
doi = {10.1117/1.OE.60.2.020902},
URL = {https://doi.org/10.1117/1.OE.60.2.020902}
}

@article{Bonod2016,
author = {Nicolas Bonod and J\'{e}r\^{o}me Neauport},
journal = {Adv. Opt. Photon.},
number = {1},
pages = {156--199},
publisher = {Optica Publishing Group},
title = {Diffraction gratings: from principles to applications in high-intensity lasers},
volume = {8},
month = {Mar},
year = {2016},
url = {https://opg.optica.org/aop/abstract.cfm?URI=aop-8-1-156},
doi = {10.1364/AOP.8.000156},
}

@article{Poole2013,
author = {Patrick Poole and Simeon Trendafilov and Gennady Shvets and Douglas Smith and Enam Chowdhury},
journal = {Opt. Express},
number = {22},
pages = {26341--26351},
publisher = {Optica Publishing Group},
title = {Femtosecond laser damage threshold of pulse compression gratings for petawatt scale laser systems},
volume = {21},
month = {Nov},
year = {2013},
url = {https://opg.optica.org/oe/abstract.cfm?URI=oe-21-22-26341},
doi = {10.1364/OE.21.026341},
}

@article{Papadopoulos2016, 
title={The Apollon 10 PW laser: experimental and theoretical investigation of the temporal characteristics}, 
volume={4}, 
DOI={10.1017/hpl.2016.34}, 
journal={High Power Laser Science and Engineering}, 
author={Papadopoulos, D.N. and Zou, J.P. and Le Blanc, C. and Chériaux, G. and Georges, P. and Druon, F. and Mennerat, G. and Ramirez, P. and Martin, L. and Fréneaux, A. and et al.},
year={2016}, 
pages={e34},
}

@inproceedings{Jerald2004,
author = {Jerald A. Britten and William A. Molander and Aleksey M. Komashko and Christopher P.J. Barty},
title = {{Multilayer dielectric gratings for petawatt-class laser systems}},
volume = {5273},
booktitle = {Laser-Induced Damage in Optical Materials: 2003},
editor = {Gregory J. Exarhos and Arthur H. Guenther and Norbert Kaiser and Keith L. Lewis and M. J. Soileau and Christopher J. Stolz},
organization = {International Society for Optics and Photonics},
publisher = {SPIE},
pages = {1 -- 7},
year = {2004},
doi = {10.1117/12.524015},
URL = {https://doi.org/10.1117/12.524015}
}

@article{Cotel2005,
author = {A. Cotel and N. Forget and C. Brach and F. Bonnemason and E. Baynard and C. Le Bris and C. Le Blanc},
booktitle = {Conference on Lasers and Electro-Optics/Quantum Electronics and Laser Science and Photonic Applications Systems Technologies},
journal = {Conference on Lasers and Electro-Optics/Quantum Electronics and Laser Science and Photonic Applications Systems Technologies},
pages = {JFB6},
publisher = {Optica Publishing Group},
title = {Characterisation of Multilayer Dielectric Grati ngs for Petawatt-class Lasers},
year = {2005},
url = {https://opg.optica.org/abstract.cfm?URI=QELS-2005-JFB6},
}

@article{Guan2013,
doi = {10.1088/1054-660X/23/11/115301},
url = {https://doi.org/10.1088/1054-660X/23/11/115301},
year = {2013},
month = {sep},
publisher = {IOP Publishing},
volume = {23},
number = {11},
pages = {115301},
author = {Guan, Heyuan and Jin, Yunxia and Liu, Shijie and Kong, Fanyu and Du, Ying and He, Kai and Yi, Kui and Shao, Jianda},
title = {Broadband trapeziform multilayer dielectric grating for femtosecond pulse compressor: design, fabrication, and analysis},
journal = {Laser Physics}
}

@article{Simin2021,
author = {Simin Zhang and Michael Tripepi and Abdallah AlShafey and Noah Talisa and Hoang T. Nguyen and Brendan A. Reagan and Emily Sistrunk and David J. Gibson and David A. Alessi and Enam A. Chowdhury},
journal = {Opt. Express},
number = {24},
pages = {39983--39999},
publisher = {Optica Publishing Group},
title = {Femtosecond damage experiments and modeling of broadband mid-infrared dielectric diffraction gratings},
volume = {29},
month = {Nov},
year = {2021},
url = {https://opg.optica.org/oe/abstract.cfm?URI=oe-29-24-39983},
doi = {10.1364/OE.439895},
}

@article{Steinmeyer2006,
author = {G\"{u}nter Steinmeyer},
journal = {Appl. Opt.},
number = {7},
pages = {1484--1490},
publisher = {Optica Publishing Group},
title = {Femtosecond dispersion compensation with multilayer coatings:  toward the optical octave},
volume = {45},
month = {Mar},
year = {2006},
url = {https://opg.optica.org/ao/abstract.cfm?URI=ao-45-7-1484},
doi = {10.1364/AO.45.001484},
}

@article{Varallyay2014,
author = {Zolt\'{a}n V\'{a}rallyay and P\'{e}ter Dombi},
journal = {Appl. Opt.},
number = {25},
pages = {5769--5774},
publisher = {Optica Publishing Group},
title = {Design of high-efficiency ultrabroadband dielectric gratings},
volume = {53},
month = {Sep},
year = {2014},
url = {https://opg.optica.org/ao/abstract.cfm?URI=ao-53-25-5769},
doi = {10.1364/AO.53.005769},
}

@article{David2019,
title = {Low-dispersion low-loss dielectric gratings for efficient ultrafast laser pulse compression at high average powers},
journal = {Optics \& Laser Technology},
volume = {117},
pages = {239-243},
year = {2019},
issn = {0030-3992},
doi = {https://doi.org/10.1016/j.optlastec.2019.04.005},
url = {https://www.sciencedirect.com/science/article/pii/S0030399218320218},
author = {David A. Alessi and Hoang T. Nguyen and Jerald A. Britten and Paul A. Rosso and Constantin Haefner}
}

@article{Guan2014,
author = {Heyuan Guan and Hui Chen and Jianbo Wu and Yunxia Jin and Fanyu Kong and Shijie Liu and Kui Yi and Jianda Shao},
journal = {Opt. Lett.},
number = {1},
pages = {170--173},
publisher = {Optica Publishing Group},
title = {High-efficiency, broad-bandwidth metal/multilayer-dielectric gratings},
volume = {39},
month = {Jan},
year = {2014},
url = {https://opg.optica.org/ol/abstract.cfm?URI=ol-39-1-170},
doi = {10.1364/OL.39.000170},
}

@article{Liu2006,
author  = {Liu, Shijie and Shen, Zicai and Kong, Weijin and Shen, Jian and Deng, Zhenxia and Zhao, Yuanan and Shao, Jianda and Fan, Zhengxiu},
title   = {Optimization of near-field optical field of multi-layer dielectric gratings for pulse compressor},
journal = {Optics Communications},
year    = {2006},
volume  = {267},
number  = {1},
pages   = {50--57},
doi     = {10.1016/j.optcom.2006.06.022}
}

@article{Bonod2006,
title = {Optical performance and laser induced damage threshold improvement of diffraction gratings used as compressors in ultra high intensity lasers},
journal = {Optics Communications},
volume = {260},
number = {2},
pages = {649-655},
year = {2006},
issn = {0030-4018},
doi = {https://doi.org/10.1016/j.optcom.2005.10.069},
url = {https://www.sciencedirect.com/science/article/pii/S0030401805011557},
author = {Nicolas Bonod and Jérôme Néauport}
}

@article{Wang2010,
author = {Jianpeng Wang and Yunxia Jin and Jianda Shao and Zhengxiu Fan},
journal = {Opt. Lett.},
number = {2},
pages = {187--189},
publisher = {Optica Publishing Group},
title = {Optimization design of an ultrabroadband, high-efficiency, all-dielectric grating},
volume = {35},
month = {Jan},
year = {2010},
url = {https://opg.optica.org/ol/abstract.cfm?URI=ol-35-2-187},
doi = {10.1364/OL.35.000187},
}

@inproceedings{Chen2017,
author = {Junming Chen and Yunxia Jin and Jianda Shao},
title = {{Design of broadband polarization-independent multilayer dielectric grating}},
volume = {10339},
booktitle = {Pacific Rim Laser Damage 2017: Optical Materials for High-Power Lasers},
editor = {Jianda Shao and Takahisa Jitsuno and Wolfgang Rudolph},
organization = {International Society for Optics and Photonics},
publisher = {SPIE},
pages = {1033911},
year = {2017},
doi = {10.1117/12.2269729},
URL = {https://doi.org/10.1117/12.2269729}
}

@article{Cao2018,
author = {Hongchao Cao and Jun Wu and Junjie Yu and Jianyong Ma},
journal = {Appl. Opt.},
number = {4},
pages = {900--904},
publisher = {Optica Publishing Group},
title = {High-efficiency polarization-independent wideband multilayer dielectric reflective bullet-alike cross-section fused-silica beam combining grating},
volume = {57},
month = {Feb},
year = {2018},
url = {https://opg.optica.org/ao/abstract.cfm?URI=ao-57-4-900},
doi = {10.1364/AO.57.000900},
}

@inproceedings{Zhang2022_2,
author = {Simin Zhang and Michael V. Tripepi and Brendan A. Reagan and Emily Sistrunk Link and Hoang T. Nguyen and David A. Alessi and Enam A. Chowdhury},
title = {{Mid-IR femtosecond laser induced damage precursor on multi-layer dielectric mirrors and gratings}},
volume = {PC12300},
booktitle = {Laser-Induced Damage in Optical Materials 2022},
editor = {Christopher Wren Carr and Detlev Ristau and Carmen S. Menoni},
organization = {International Society for Optics and Photonics},
publisher = {SPIE},
pages = {PC123000R},
year = {2022},
doi = {10.1117/12.2641646},
URL = {https://doi.org/10.1117/12.2641646}
}

@article{Su2026, 
title={Ultrafast laser interaction with dielectric–metal hybrid coatings: a two-dimensional finite-difference time-domain modeling study}, 
volume={14}, 
DOI={10.1017/hpl.2026.10161}, 
journal={High Power Laser Science and Engineering}, 
author={Su, Ziyao and Chowdhury, Enam A.}, 
year={2026}, 
pages={e78}
}

@article{Su2026_2,
author = {Ziyao Su and Enam A. Chowdhury},
journal = {Opt. Lett.},
number = {15},
pages = {4236--4239},
publisher = {Optica Publishing Group},
title = {Pulse-duration scaling of ultrafast laser-induced damage threshold in hybrid gratings},
volume = {51},
month = {Aug},
year = {2026},
url = {https://opg.optica.org/ol/abstract.cfm?URI=ol-51-15-4236},
doi = {10.1364/OL.608170},
}

@inproceedings{Su2026_3,
author = {Johnny Eschbach and Ziyao Su and Enam A. Chowdhury},
title = {Keldysh-ionization-based FDTD modeling and Bayesian optimization of laser-induced damage thresholds in hybrid gratings},
volume = {7842},
booktitle = {Laser-Induced Damage in Optical Materials: 2026},
editor = {Carmen S. Menoni; Michael D. Thomas; Marco Jupé; Eyal Feigenbaum; MJ Soileau},
organization = {International Society for Optics and Photonics},
publisher = {SPIE},
pages = {14344-47},
year = {2026},
}

@article{Zhang2021,
author = {Simin Zhang and Michael Tripepi and Abdallah AlShafey and Noah Talisa and Hoang T. Nguyen and Brendan A. Reagan and Emily Sistrunk and David J. Gibson and David A. Alessi and Enam A. Chowdhury},
journal = {Opt. Express},
number = {24},
pages = {39983--39999},
publisher = {Optica Publishing Group},
title = {Femtosecond damage experiments and modeling of broadband mid-infrared dielectric diffraction gratings},
volume = {29},
month = {Nov},
year = {2021},
url = {https://opg.optica.org/oe/abstract.cfm?URI=oe-29-24-39983},
doi = {10.1364/OE.439895},
}

@article{Neauport2010_1,
author = {J. N{\'e}auport and N. Bonod and S. Hocquet and S. Palmier and G. Dupuy},
journal = {Opt. Express},
number = {23},
pages = {23776--23783},
publisher = {Optica Publishing Group},
title = {Mixed metal dielectric gratings for pulse compression},
volume = {18},
month = {Nov},
year = {2010},
url = {https://opg.optica.org/oe/abstract.cfm?URI=oe-18-23-23776},
doi = {10.1364/OE.18.023776},
}

@article{Xu2019,
author = {Jiao Xu and Xi Zou and Junming Chen and Yibi Zhang and Yonglu Wang and Yunxia Jin and Fanyu Kong and Hongchao Cao and Peng Chen and Jianda Shao},
journal = {Opt. Lett.},
number = {11},
pages = {2871--2874},
publisher = {Optica Publishing Group},
title = {Metal dielectric gratings with high femtosecond laser damage threshold of twice as much as that of traditional gold gratings},
volume = {44},
month = {Jun},
year = {2019},
url = {https://opg.optica.org/ol/abstract.cfm?URI=ol-44-11-2871},
doi = {10.1364/OL.44.002871},
}

@article{Stankevicius2020,
title = {Diffraction efficiency optimization of multilayer dielectric mirror-based gratings for 1030 nm femtosecond lasers},
journal = {Optics \& Laser Technology},
volume = {126},
pages = {106071},
year = {2020},
issn = {0030-3992},
doi = {https://doi.org/10.1016/j.optlastec.2020.106071},
url = {https://www.sciencedirect.com/science/article/pii/S003039921931309X},
author = {Lukas Stankevičius and Tomas Tamulevičius and Andrius Žutautas and Mindaugas Juodėnas and Kestutis Juškevičius and Ramutis Drazdys and Sigitas Tamulevičius}
}

@article{Bashir2026,
author = {Danish Bashir and Thomas Graf and Marwan Abdou Ahmed},
journal = {Opt. Express},
number = {10},
pages = {18933--18947},
publisher = {Optica Publishing Group},
title = {Pulse compressor grating-waveguide structure for high-power chirped pulse amplification at wavelengths around 2$\mu$m},
volume = {34},
month = {May},
year = {2026},
url = {https://opg.optica.org/oe/abstract.cfm?URI=oe-34-10-18933},
doi = {10.1364/OE.600328},
}

@article{Han2023,
author  = {Han, Yuxing and Li, Zhaoyang and Zhang, Yibin and Kong, Fanyu and Cao, Hongchao and Jin, Yunxia and Leng, Yuxin and Li, Ruxin and Shao, Jianda},
title   = {400 nm ultra-broadband gratings for near-single-cycle 100 Petawatt lasers},
journal = {Nature Communications},
year    = {2023},
volume  = {14},
number  = {1},
pages   = {3632},
doi     = {10.1038/s41467-023-39164-3},
url     = {https://doi.org/10.1038/s41467-023-39164-3}
}

@misc{Hugonin2025,
title={RETICOLO software for grating analysis}, 
author={Jean Paul Hugonin and Philippe Lalanne},
year={2025},
eprint={2101.00901},
archivePrefix={arXiv},
primaryClass={physics.optics},
url={https://arxiv.org/abs/2101.00901}, 
}

@InProceedings{Olson2025,
title = 	 {Ax: A Platform for Adaptive Experimentation},
author =       {Olson, Miles and Santorella, Elizabeth and Tiao, Louis C. and Cakmak, Sait and Garrard, Mia and Daulton, Samuel and Lin, Zhiyuan Jerry and Ament, Sebastian and Beckerman, Bernard and Onofrey, Eric and Igusti, Paschal and Lara, Cristian and Letham, Benjamin and Cardoso, Cesar and Shen, Shiyun Sunny and Lin, Andy Chenyuan and Grange, Matthew and Kashtelyan, Elena and Eriksson, David and Balandat, Maximilian and Bakshy, Eytan},
booktitle = 	 {Proceedings of the Fourth International Conference on Automated Machine Learning},
pages = 	 {21/1--25},
year = 	 {2025},
editor = 	 {Akoglu, Leman and Doerr, Carola and van Rijn, Jan N. and Garnett, Roman and Gardner, Jacob R.},
volume = 	 {293},
series = 	 {Proceedings of Machine Learning Research},
month = 	 {08--11 Sep},
publisher =    {PMLR},
url = 	 {https://proceedings.mlr.press/v293/olson25a.html}
}

@inproceedings{Balandat2020,
author = {Balandat, Maximilian and Karrer, Brian and Jiang, Daniel and Daulton, Samuel and Letham, Ben and Wilson, Andrew G and Bakshy, Eytan},
booktitle = {Advances in Neural Information Processing Systems},
editor = {H. Larochelle and M. Ranzato and R. Hadsell and M.F. Balcan and H. Lin},
pages = {21524--21538},
publisher = {Curran Associates, Inc.},
title = {BoTorch: A Framework for Efficient Monte-Carlo Bayesian Optimization},
url = {https://proceedings.neurips.cc/paper_files/paper/2020/file/f5b1b89d98b7286673128a5fb112cb9a-Paper.pdf},
volume = {33},
year = {2020}
}

\end{document}